\documentclass[12pt]{elsarticle} % Ensure 12pt font

\usepackage[a4paper, margin=3cm]{geometry} % Set 3 cm margins on all sides
\usepackage{setspace} % Required for double spacing
\usepackage{amsmath,amssymb,amsfonts}
\providecommand{\PP}{\mathbb{P}}
\providecommand{\norm}[1]{\ensuremath{\left\lVert #1\right\rVert}}
\usepackage{bbm} % Required by existing indicator-function notation
\usepackage{algorithm}
\usepackage{algpseudocode}
\usepackage{graphicx}
\usepackage{textcomp}
\usepackage{xcolor}
\usepackage{etoolbox} % marks corrected bibliography entries in blue
\usepackage{caption}
\usepackage{tabularx}
\usepackage{array}
\usepackage{comment}
\usepackage{float}
\usepackage{placeins}
\usepackage{subfig}
\usepackage{booktabs}
\usepackage{array}
\usepackage{enumitem}
\usepackage{hyperref} % For clickable references
\hypersetup{
    hidelinks,
    pdfauthor={Ahmed Alfatlawi, Masoud H. Nazari},
    pdftitle={Physics-Informed AI and Stochastic Hybrid Systems for Early Contingency Detection in Data Center-Integrated Power Grids}
}
\usepackage{makecell}
\usepackage[font=normalsize]{caption}
\makeatletter
\patchcmd{\pprintMaketitle}
  {\ifvoid\keybox\else\unvbox\keybox\par\vskip10pt\fi
   \hrule\vskip12pt}
  {\ifvoid\keybox\else\unvbox\keybox\par\vskip10pt\fi}
  {}{\PackageWarning{elsarticle}{Rule patch failed}}
\makeatother

\begin{document}

\begin{frontmatter}

\title{Physics-Informed AI and Stochastic Hybrid Systems for
Early Contingency Detection in Data Center-Integrated
Power Grids}
\author{Ahmed Alfatlawi\fnref{ced}}
\author{Masoud H. Nazari\corref{cor1}}
\ead{masoud.nazari@wayne.edu}

\cortext[cor1]{Corresponding author: Masoud H. Nazari.}

\fntext[ced]{Ahmed Alfatlawi acknowledges scholarship support 
from the Higher Committee for Education Development in Iraq (HCED).}

\address{Department of Electrical and Computer Engineering, Wayne State University, Detroit, Michigan, USA.}

\begin{abstract}
The integration of hyperscale data centers into electric power systems introduces new challenges for grid reliability and dynamic security. Computational workloads, cooling systems, power electronic interfaces and uninterruptible power supplies can produce rapid demand variations resembling physical or cyber-induced disturbances. This paper proposes a physics-informed spatio-temporal graph neural network method for early detection, identification and risk assessment of contingencies. Continuous grid and data center dynamics are integrated with discrete operating modes and state-dependent stochastic transitions. 
The proposed method incorporates stochastic hybrid system observer at the inference stage to classify contingencies and data-center operating variations from bus voltages, relative angles, and generator speeds.
The accuracy of the contingency detection method is validated on the modified IEEE 39-bus system with 700 MW of integrated data center. The framework provides a basis for physics-consistent monitoring and proactive risk management in power systems with large computational loads.
\end{abstract}

\begin{keyword} Contingency detection, data centers, graph neural networks, topology-informed learning, stochastic hybrid systems.       
\end{keyword}

\end{frontmatter}

\section{Introduction}
\label{Sec1}

\begin{figure}[t]
\centering
\includegraphics[width=.94\linewidth]{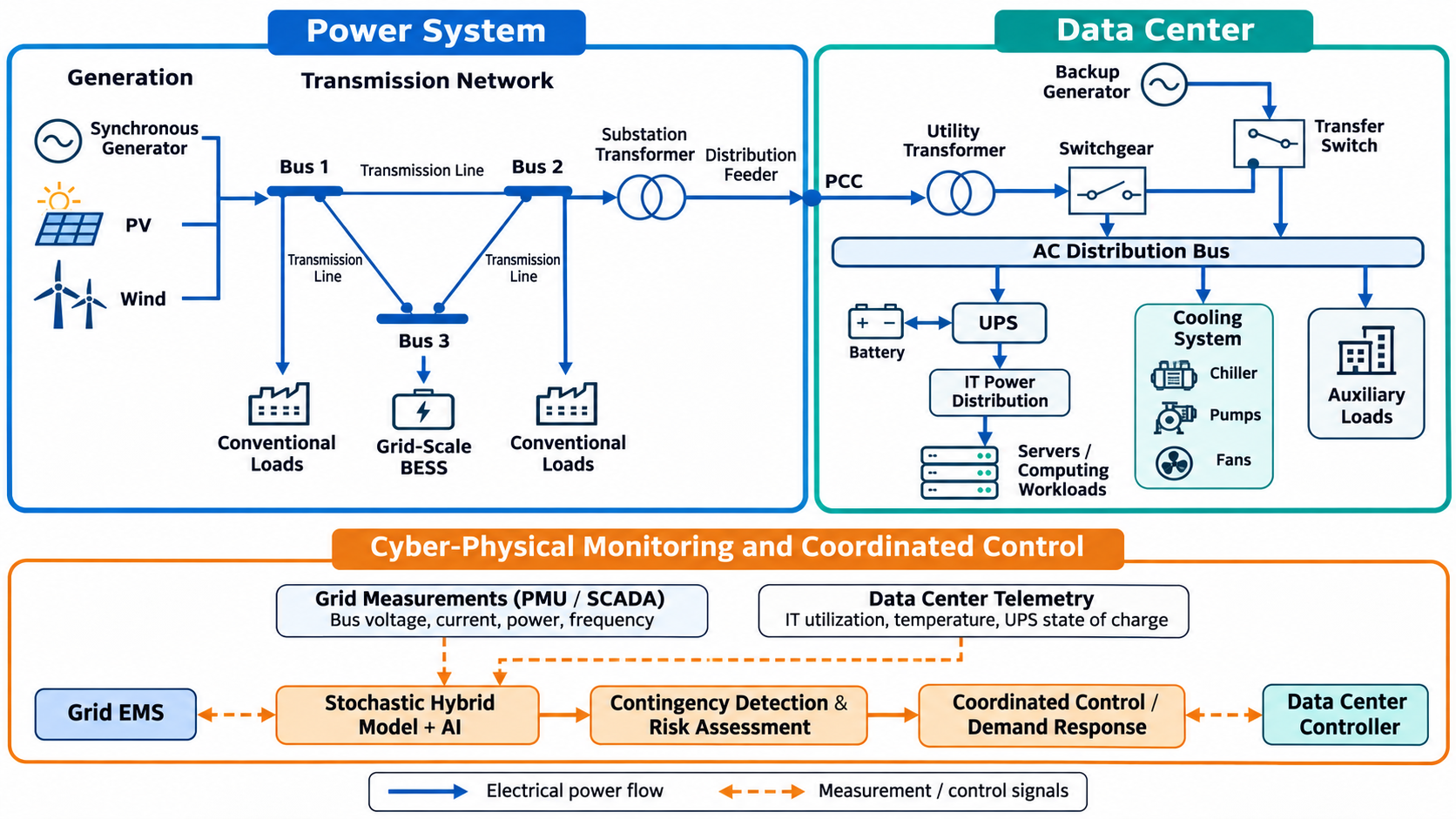}
\caption{Integrated power system and data center architecture, including computational, thermal and storage subsystems.}
\label{fig:PwrDC}
\end{figure}

The increasing integration of large-scale data centers into
electric power systems introduces new challenges for grid
monitoring, contingency detection, and secure operation.
Driven by the rapid growth of cloud computing and artificial
intelligence applications, hyperscale data centers are becoming
major electricity consumers whose power demand can
significantly influence transmission-network operating
conditions \cite{masanet2020recalibrating,iea2024dc}.
Unlike conventional static loads, data centers consist of
interconnected electrical, computational, and thermal
subsystems with different dynamic characteristics.
Consequently, variations in their operating conditions
may produce changes in power consumption, bus voltages,
and system frequency (Figure \ref{fig:PwrDC}).

The integration of such large and dynamically responsive
loads introduces an additional challenge for power system
contingency detection. In particular, changes caused by
normal data-center operation or demand-response actions
may exhibit characteristics similar to those associated
with cyber-physical contingencies.
Distinguishing between legitimate load variations,
intentional control actions, and unexpected system
disturbances is therefore essential for reliable
contingency detection. Failure to detect actual
contingencies in a timely manner can delay corrective
actions and increase the risk of cascading outages
\cite{HF1,HF2,zhai2020identifying}.

Existing contingency detection methods can be broadly
classified into optimization-based, statistical,
numerical, and artificial intelligence approaches.
Optimization-based techniques provide systematic
representations of system operating conditions but
may become computationally demanding as the number
of candidate contingencies increases
\cite{opt1,opt2,opt3}.
Statistical methods identify abnormal behavior from
measured data, although their performance may depend
strongly on the available operating scenarios
\cite{sta1,sta2,sta3,sta4}.
Numerical approaches rely on mathematical models
and measurement information, making their performance
sensitive to modeling assumptions and data quality
\cite{num1,HF2,num3}.
Machine learning techniques have also been investigated
for power system fault and contingency identification.
However, purely data-driven classifiers may experience
limited generalization when operating conditions,
network topology, or disturbance characteristics
differ from those represented in their training data
\cite{heidari2022accurate,ZAKARIYA2023108928,
Guo2023,learn1,9664189}.

Stochastic hybrid systems (SHS) provide a suitable
mathematical framework for representing the interaction
between continuous power system dynamics and discrete
contingency events. Within this framework, physical,
control, and measurement contingencies can be modeled
as switching events that modify the corresponding
system dynamics, control channels, or measurement
relationships \cite{cd1,cd2,yin2022joint}.
Previous SHS-based approaches have employed
state estimation, observer dynamics, and comparisons
among candidate switching scenarios to identify
contingencies. Nevertheless, the computational burden
associated with evaluating a large number of possible
contingency models remains an important limitation
for larger power networks.

To address this challenge, this paper develops a physics-informed graph neural network (GNN) grounded in a stochastic hybrid system (SHS) formulation for contingency detection and classification. The proposed detector integrates topology-aware graph aggregation with causal temporal encoding to capture both spatial dependencies across the power network and the temporal evolution of system dynamics. The SHS formulation provides the theoretical foundation for modeling event-dependent system responses and distinguishing among contingency modes based on their dynamic signatures. The proposed framework is hereafter referred to as the stochastic hybrid graph neural network (SH-GNN).

In our previous studies on SHS-based learning~\cite{MHN24_LSHS,Varmazyari2025NAPS}, long short-term memory (LSTM) networks were employed for fault classification. However, these methods exhibited relatively high classification errors in scenarios involving concurrent data center interruptions and power system contingencies. To overcome this limitation, the proposed SH-GNN explicitly incorporates the underlying power network topology and exploits spatiotemporal dependencies that conventional LSTM-based classifiers do not inherently capture~\cite{Rafique2021LSTM}. The SH-GNN method scales efficiently to large power systems while improving contingency detection accuracy, reducing detection latency, and minimizing false alarms.

The main contributions of this
paper are summarized as follows: 1) An integrated SHS model linking grid electromechanical dynamics, computational demand, cooling, UPS operation and discrete contingencies. 2) An SH-GNN classifier using mode-dependent observer innovations and network structure. 3) A systematic investigation of the
ability to distinguish contingencies from
legitimate data-center load variations
and demand-response operations. 4) A comparative evaluation framework
to assess detection accuracy,
detection delay, computational efficiency,
and robustness against conventional
learning-based contingency detection methods.

The remainder of the paper is organized as follows. Section~\ref{Sec2} develops the contingency-dependent stochastic hybrid formulation and summarizes the electrically coupled data-center and demand-response model. Section~\ref{Sec3} introduces the SH-GNN detection method, including its relationship to contingency modes, graph-based inference, and offline causal-input evaluation. Section~\ref{Sec4} presents the simulation results for the IEEE 39-bus system with an integrated data center, along with a detailed description of the simulation setup, independent testing procedures, and offline causal-replay evaluation. Finally, Section~\ref{Sec5} summarizes the key findings and outlines directions for future research.
%~~~~~~~~~~~~~~~~~~~~~~~~~~~~~~~~~~~~~~~~~~~~~~~~~~~~~~

\section{Hybrid System Modeling of Power Systems Under Contingency Conditions}
\label{Sec2}

Contingencies cause abrupt changes in power-system topology and/or parameters and can be represented as stochastic discrete events that switch the governing continuous dynamics. These events may also produce instantaneous changes in algebraic variables, such as a sudden voltage drop. The interplay between discrete contingency events and continuous system dynamics yields an SHS representation \cite{yin2022joint}. The resulting randomly switching system can be expressed as \cite{cd2}:

\begin{align} \label{RSLSx}
    \frac{dx(t)}{dt} &= f(x(t), \alpha(t), u(t)) + \sigma_x(x(t), \alpha(t)) \frac{W_x(t)}{dt} \\ \label{RSLSy}
    \frac{dy(t)}{dt} &= g(x(t), \alpha(t)) + \sigma(t) \frac{dW}{dt}
\end{align}
where $x(t)$ is the continuous state vector of the power system, $u(t)$ denotes control inputs at controllable nodes, including generators and data centers participating in demand response, and $y(t)$ is the cumulative observation process used for system monitoring, such as voltage, frequency, or power flow. The nonlinear functions $f$ and $g$ describe the power-system dynamics and observation mapping, respectively, while $\sigma_x$ and $\sigma$ are diffusion coefficients characterizing the process and observation noise intensities. The discrete mode $\alpha \in \mathcal{M}=\{1,2,3,\dots,m\} $ is a Markov chain representing the contingency configuration. The processes $W_x(t)$ and $W(t)$ are standard Brownian motions modeling random system perturbations—including small fluctuations in data-center demand and renewable generation—and observation noise, respectively.

The functions $f$ and $g$ can be constructed from established component and network models, including generator swing equations, frequency-regulation dynamics, active- and reactive-power control models, data-center dynamics, and power-flow equations. Algebraic network constraints can be incorporated through an appropriate reduced-order representation or a stochastic differential-algebraic formulation.
This paper focuses on modeling transmission systems with integrated data centers and employs local linearization to approximate the nonlinear dynamics and observation equations in \eqref{RSLSx} and \eqref{RSLSy}. Nonlinear analysis, particularly for distribution systems, is left for future work.

%{\color{blue}\noindent\textit{Scope of the mathematical formulation.} The diffusion-driven and Markov-switching equations above are a general theoretical description; their stochastic coefficients, switching rates, and mode-specific linearized matrices are not identified from the experimental trajectories. The numerical dataset is generated with a prescribed-event, reduced-order generator--network model, rather than by integrating the It\^o stochastic equations. Accordingly, the linearization provides a mode-dependent interpretation and is not claimed to be the solver used to produce every sample. \textbf{I don't understand this paragraph.}}

For each contingency mode \(i\), let \((\bar{x}_i,\bar{u}_i)\) denote a feasible equilibrium satisfying
\[
f(\bar{x}_i,i,\bar{u}_i)=0.
\]
Define the state and control deviations as
\[
\Delta x(t)=x(t)-\bar{x}_i,
\qquad
\Delta u(t)=u(t)-\bar{u}_i.
\]
A first-order Taylor expansion of the system dynamics and measurement mapping yields the following linearized stochastic hybrid model, expressed in Itô form:
\begin{align}
\frac{d\Delta x(t)}{dt}
&=
A(\alpha(t))\Delta x(t)
+B(\alpha(t))\Delta u(t)
+G_{\alpha(t)} \frac{dW_x(t)}{dt}, \label{LinSHSx}\ \\
\frac{dy(t)}{dt}
&=
\bar{y}{\alpha(t)}
+C{\alpha(t)}\Delta x(t)
+\sigma(t) \frac{dW(t)}{dt}, \label{LinSHSy}
\end{align}
where
\begin{align}
A_i&=\left.\frac{\partial f}{\partial x}\right|_{(\bar{x}_i,i,\bar{u}i)},&
B_i&=\left.\frac{\partial f}{\partial u}\right|{(\bar{x}_i,i,\bar{u}i)},\
C_i&=\left.\frac{\partial g}{\partial x}\right|{(\bar{x}_i,i)}, \ &
G_i&=\sigma_x(\bar{x}_i,i), \ &
\bar{y}_i&=g(\bar{x}_i,i).
\end{align}

Here, \(A_i\) describes the small-signal power-system dynamics under contingency configuration \(i\), incorporating the effects of network topology, generator dynamics, and data-center load characteristics. The matrix \(B_i\) describes how generator controls and data-center flexibility influence these dynamics. The matrix \(C_i\) maps state deviations to monitored quantities, such as bus voltage angles, frequencies, and transmission-line power flows. Because \(y(t)\) is a cumulative observation process, \(\bar{y}_i\) represents the nominal measurement level appearing in its drift. The diffusion matrix \(G_i\) approximates the intensity of small stochastic disturbances, while \(\sigma(t)\) characterizes measurement noise.

The contingency configuration evolves according to a continuous-time Markov chain:
\[
\Pr\{\alpha(t+h)=j\mid\alpha(t)=i\}
=q_{ij}h+o(h),\qquad j\neq i,
\]
where \(q_{ij}\) is the transition rate from configuration \(i\) to configuration \(j\). Thus, the model combines continuous small-signal dynamics within each configuration with discrete transitions between contingency configurations.

When mode-specific equilibria are used, a transition from \(i\) to \(j\) requires
\[
\Delta x(t^+)=\Delta x(t^-)+\bar{x}_i-\bar{x}_j,
\]
assuming that the underlying dynamic states remain continuous. This update accounts for the change in reference operating point following a contingency.

The model is valid locally around each feasible operating point. It assumes that algebraic network variables have been eliminated or otherwise incorporated into the reduced dynamics, and approximates the process diffusion coefficient by its equilibrium value. The stochastic term in the original state equation should be written as \(\sigma_x(x(t),\alpha(t))\,dW_x(t)\) in Itô form. 

%{\color{blue}The time-derivative expressions involving Brownian motion in Eqs.~\eqref{RSLSx}--\eqref{LinSHSy} are formal shorthand for stochastic differentials, not ordinary differentiable sample paths. They are retained here to preserve the general SHS formulation and are not numerically evaluated in this study. \textbf{We should not use this kinda disclaimers in the paper. As if we are contradicting our own formulations. Even if the simulation is not 100\% following the formulation, we need to find an angle to connect them.}}

{\color{black}For the data-center-integrated system, the mode $\alpha(t)$ identifies the active contingency configuration (e.g., a line or generator outage), whereas $W_x(t)$ can represent an idealized stochastic component of data-center demand fluctuations. These have different roles: a change in $\alpha(t)$ alters the network configuration, while load perturbations enter the physical dynamics through $f$ and, when stochastic forcing is assumed, $\sigma_x$. 
%In the current MATLAB experiments, the data-center load and demand-response events are prescribed deterministically; neither Brownian forcing nor Markov transition rates have been calibrated. 
%The proposed GNN in Section~3 will infer the contingency class from electrical responses, rather than cause the switching of $\alpha(t)$.}

 A contingency typically originates in a specific component or region of the power system, although its effects may propagate throughout the network. Consequently, the mode-dependent state matrices \(A(\alpha)\) may retain similar dynamic characteristics across contingency scenarios; however, localized changes do not necessarily preserve common eigenvalues. Contingencies are classified as physical or cyber according to their origin, and either type can affect power-system stability and operation.

\subsection{Data Center Dynamic Model}
\label{sec:dcmodel}
% ==================================================================

The data center is represented as an electrical load in the implemented generator--network model; fast UPS and slow cooling demand response (DR) are imposed as electrically coupled load changes, rather than as a detailed thermodynamic or UPS-hardware model.

{\color{black}Let $P_{\mathrm{DC},k}^{0}$ be the nominal data-center active demand at connection bus $k$, $P_{\mathrm{DR},k}(t)\geq 0$ denote a commanded reduction in grid demand, and $\xi_{\mathrm{DC},k}(t)$ a possible workload perturbation. The operating demand and its network-admittance representation are}
\begin{equation}
{\color{black}
P_{\mathrm{DC},k}(t)=P_{\mathrm{DC},k}^{0}-P_{\mathrm{DR},k}(t)+\xi_{\mathrm{DC},k}(t),\qquad
\Delta Y_{L,k}(t)=\frac{\Delta P_{L,k}(t)}{S_{\mathrm{base}}|V_{0,k}|^{2}}.
}
\label{eq:dc_power_load_04}
\end{equation}
Here $S_{\mathrm{base}}=100$ MVA and $V_{0,k}$ is the prefault bus voltage; $\Delta P_{L,k}(t)$ is the change in active grid demand, so that positive DR produces $\Delta P_{L,k}=-P_{\mathrm{DR},k}$ when $\xi_{\mathrm{DC},k}=0$. This constant-impedance approximation is evaluated around the converged AC operating point.

}

{\color{black}For the time-dependent DR scenarios, the UPS and cooling reductions follow first-order step responses,}
\begin{equation}
{\color{black}
P_{\mathrm{DR},r}(t)=
\begin{cases}
0, & t<t_{\mathrm{on}},\\
P_{r}^{\star}\!\left(1-e^{-(t-t_{\mathrm{on}})/\tau_r}\right), & t\ge t_{\mathrm{on}},
\end{cases}
\quad r\in\{\mathrm{UPS},\mathrm{cool}\}.
}
\label{eq:dc_DR_04}
\end{equation}
{\color{black}The parameters for the data center in Figure \ref{fig:ieee39} are $\tau_{\mathrm{UPS}}=0.05$ s, $P_{\mathrm{UPS}}^{\star}\leq5.6$ MW and $\tau_{\mathrm{cool}}=8$ s, $P_{\mathrm{cool}}^{\star}\leq42$ MW. The 42-MW cooling reduction is also evaluated in static AC power flow. These prescribed response trajectories change the network load but do not add explicit thermal or actuator differential states. Thus, data-center variations primarily perturb the physical response, while the contingency mode $\alpha(t)$ selects the relevant network configuration. This distinction provides the physical context for contingency inference by the SH-GNN framework.

\subsection{Stochastic Hybrid Contingency Modeling}
We define $\sigma=(s_G,s_{DC},s_C,s_M)\in\mathcal S=\{1,\ldots,M\}$, representing network, data center, control and measurement conditions. There are discrete operating modes. 
\begin{table}[t]
\caption{Operating and contingency categories.}
\centering\small
\begin{tabularx}{\linewidth}{lXX}\toprule
Category & Example & Model impact\\\midrule
Normal & Workload ramp, cooling adjustment, scheduled UPS dispatch & Facility demand and states\\
Physical & Line or generator outage & Admittance and generation dynamics\\
Data center & UPS/cooling failure, unplanned disconnection & Facility states and demand\\
Control & Unauthorized or erroneous control command & Inputs and policies\\
Measurement & Sensor failure or false data & Output model\\
Cascading & Sequential equipment failures & Coupled mode transitions\\\bottomrule
\end{tabularx}
\end{table}
The discrete state of SHS evolves 
through transitions among operating modes, governed by 
state-dependent stochastic switching rates. For any two distinct 
modes $i\ne j$, the conditional probability of transitioning from 
mode $i$ to mode $j$ over an infinitesimal time interval $dt$ is 
given by
\begin{equation}
\PP(\sigma(t+dt)=j\mid\sigma(t)=i,x,\xi)=q_{ij}(x,\xi)dt+o(dt).
\end{equation}
The generator $Q=[q_{ij}]$ satisfies
\begin{equation}
q_{ij}\ge0,\quad q_{ii}=-\sum_{j\ne i}q_{ij}.
\end{equation}
A physics-informed hazard is proposed:
\begin{equation}
q_{ij}(x,\xi)=a_{ij}q_{ij}^0\exp[\beta_{ij}^\top\phi(x,\xi)+g_{\theta,ij}(x,\xi)].
\end{equation}
Here $a_{ij}$ masks inadmissible transitions, $q_{ij}^0$ is a baseline rate, and $g_{\theta,ij}$ is a bounded learned correction. The proposed risk indicator vector is
\begin{equation}
\phi(x,\xi)=[\Delta f,|\mathrm{ROCOF}|,\max_\ell |P_\ell|/P_\ell^{\max},
\min_i V_i,|\dot P_{DC}|,T_{DC}-T_{DC}^{ref},SOC_{DC},\xi^\top]^\top .
\end{equation}
The learned correction captures nonlinear dependencies, while the admissibility mask excludes physically impossible transitions.
%
%\subsection{History-dependent stress}
The likelihood of a contingency is generally history-dependent. To capture this temporal dependence, a stress-memory variable is introduced for each transmission line. Specifically, for transmission line $\ell$, the loading ratio, accumulated stress dynamics, and failure transition rate are modeled as follows:
\begin{align}
r_\ell&=|P_\ell|/P_\ell^{\max},\\
\dot\xi_\ell&=-\rho_\ell\xi_\ell+[r_\ell-1]_+,\\
q_\ell&=q_\ell^0\exp(\beta_1r_\ell+\beta_2\xi_\ell).
\end{align}
The augmented continuous state $\bar x=[x^\top,\xi^\top]^\top$ restores a Markov representation for the specified stress memory.

\section{AI-driven Contingency Detection}
\label{Sec3}
\begin{figure}[t]
\centering
\includegraphics[width=.94\linewidth]{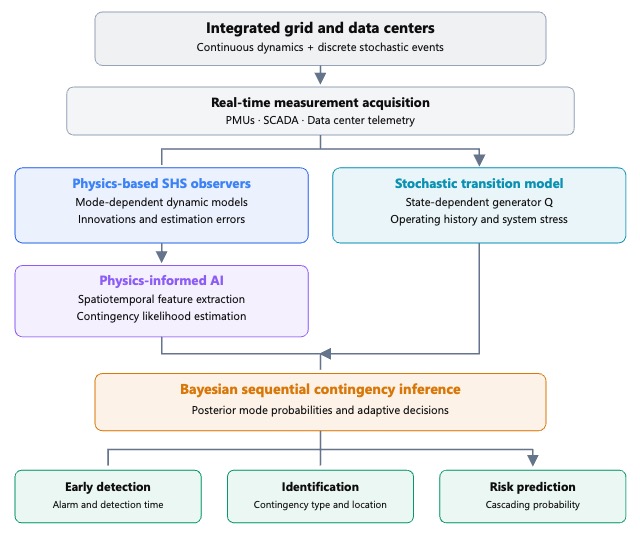}
\caption{Proposed SH-GNN framework for early contingency detection, identification and cascading risk prediction.}
\label{fig:Flowchart}
\end{figure}

The architecture in Figure ~\ref{fig:Flowchart} combines physics-based estimation, stochastic switching and learning-based evidence.
The continuous-state dynamics of the SHS are governed by mode-dependent state-space models between successive discrete transitions. Following time discretization, the system dynamics and measurement equations can be expressed as:
\begin{align}
x_{k+1}&=F_{\sigma_k}x_k+B^d_{\sigma_k}u_k+b^d_{\sigma_k}+w_k,\\
y_k&=C_{\sigma_k}x_k+d_{\sigma_k}+v_k.
\end{align}
An observer bank produces
\begin{align}
\hat x_{k|k-1}^{(i)}&=F_i\hat x_{k-1|k-1}^{(i)}+B_i^du_{k-1}+b_i^d,\\
r_k^{(i)}&=y_k-C_i\hat x_{k|k-1}^{(i)}-d_i,\\
\hat x_{k|k}^{(i)}&=\hat x_{k|k-1}^{(i)}+K_k^{(i)}r_k^{(i)}.
\end{align}
An interacting multiple-model implementation mixes estimates according to transition probabilities.
For continuous observations $dY=(C_jx+d_j)dt+R^{1/2}dV$, an observer obeys
\begin{equation}
d\hat x_i=(A_i\hat x_i+B_iu+b_i)dt+L_i[dY-(C_i\hat x_i+d_i)dt].
\end{equation}
With $e_i=x-\hat x_i$, the true mode $j$ yields
\begin{align}
de_i={}&[(A_i-L_iC_i)e_i+(A_j-A_i)x-L_i(C_j-C_i)x\notag\\
&+(B_j-B_i)u+b_j-b_i-L_i(d_j-d_i)]dt\notag\\
&+G_jdW-L_iR^{1/2}dV .
\end{align}
Physical, control, measurement and facility events affect different terms. The true error is unavailable online, so innovations and observer discrepancies are used. The augmented system $X=[x^\top,e_1^\top,\ldots,e_M^\top]^\top$ supports generation of training signatures.
%\subsection{Physics-based features and spatiotemporal learning}

Physics-based feature extraction and spatiotemporal learning are integrated to capture the underlying physical characteristics, spatial dependencies, and temporal evolution of cyber-physical contingencies (Figure~\ref{fig:Detection}).
\begin{align}
J_k^{(i)}&=(r_k^{(i)})^\top(S_k^{(i)})^{-1}r_k^{(i)},\\
\psi_k&=[(r_k^{(1)})^\top,\ldots,(r_k^{(M)})^\top,J_k^{(1)},\ldots,J_k^{(M)},\notag\\
&\qquad \Delta\hat x_k^\top,\Delta f_k,\mathrm{ROCOF}_k,\Delta P_{\ell,k}^\top,\Delta P_{DC,k}^\top,\Delta T_{DC,k}^\top]^\top,\\
\Psi_k&=[\psi_{k-L+1},\ldots,\psi_k].
\end{align}
The features are mapped to buses or edges according to measurement locations, with global statistics broadcast as appropriate. A graph neural network uses the available topology:
\begin{align}
H_k^{(l+1)}&=\varphi(\widetilde D^{-1/2}\widetilde A\widetilde D^{-1/2}H_k^{(l)}W^{(l)}),\\
h_k&=\mathrm{GRU}_\theta(h_{k-1},H_k),\\
c_k^{(i)}&=\PP_\theta(\sigma_k=i\mid\Psi_k).
\end{align}
The graph is constructed from known topology. Additional heads estimate location, magnitude and confidence.

% \begin{figure}[t]
\begin{figure}[!htbp]

\centering
\includegraphics[width=0.85\linewidth,height=0.28\textheight,keepaspectratio]{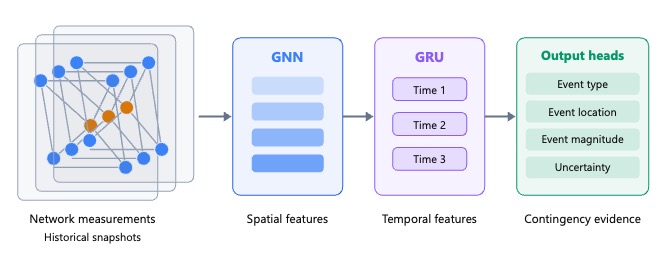}

\caption{Graph and temporal AI architecture for extracting spatial and dynamic contingency signatures.}
\label{fig:Detection}
\end{figure}

%\subsection{Physics-informed training}
% Following the principles of physics-constrained learning \cite{raissi2019}, the proposed learning framework incorporates the governing physical equations, operational constraints, and stochastic transition dynamics. \textbf{(Please fill empty spaces in the paper to reach 22 page limit.)}
%{\color{blue}Following the principles of physics-constrained learning \cite{raissi2019}, 
The SH-GNN incorporates the governing physical equations, operational constraints, and stochastic transition dynamics.}
\begingroup
\allowdisplaybreaks[3]
\begin{align}
\mathcal L={}&\mathcal L_{cls}+\alpha_1\mathcal L_{dyn}+\alpha_2\mathcal L_{PF}+\alpha_3\mathcal L_{DC}
+\alpha_4\mathcal L_{trans}+\alpha_5\mathcal L_{cal},\\
\mathcal L_{cls}&=-N_s^{-1}\sum_{k,i}\omega_i z_k^{(i)}\log c_k^{(i)},\\
\mathcal L_{dyn}&=N_s^{-1}\sum_k\norm{\tilde x_{k+1}-f^d_{\sigma_k}(\tilde x_k,u_k)}_{W_x}^2,\\
\mathcal L_{PF}&=N_s^{-1}\sum_k\norm{g_{\sigma_k}(\tilde x_k,\tilde z_k,u_k)}_{W_g}^2,\\
\mathcal L_{DC}&=\mathcal L_{workload}+\mathcal L_{thermal}+\mathcal L_{storage}+\mathcal L_{limits},\\
\mathcal L_{trans}&=-\sum_{n=1}^{N_J}\log q_{\sigma(t_n^-),\sigma(t_n)}
+\int_0^T\sum_{j\ne\sigma(t)}q_{\sigma(t),j}dt,\\
\mathcal L_{cal}&=N_s^{-1}\sum_{k,i}(c_k^{(i)}-z_k^{(i)})^2.
\end{align}
\endgroup
The transition loss applies to fully observed training trajectories. Auxiliary state prediction heads are required for the dynamic and algebraic consistency losses, with reset maps incorporated at jumps. Probability calibration on an independent validation set corrects the effects of class weighting and sampling imbalance.

\subsection{Bayesian Sequential Inference}
To infer the discrete operating mode of the SHS from sequential 
measurements, a Bayesian filtering framework is employed. Let $\pi_k^{(i)}=\PP(\sigma_k=i\mid\mathcal Y_k)$. A frozen-generator approximation gives
\begin{align}
T_k&=\exp[Q(\hat x_{k-1},\hat\xi_{k-1})\Delta t],\\
\bar\pi_k^{(i)}&=\sum_j T_{k,ji}\pi_{k-1}^{(j)},\\
\ell_{P,k}^{(i)}&=\frac{\exp(-J_k^{(i)}/2)}{\sqrt{(2\pi)^{n_y}\det S_k^{(i)}}},\\
\pi_k^{(i)}&=\frac{\ell_{P,k}^{(i)}\bar\pi_k^{(i)}}{\sum_j\ell_{P,k}^{(j)}\bar\pi_k^{(j)}}.
\end{align}
This is related to classical nonlinear filtering for hidden modes \cite{wonham1965}. The state-dependent generator can alternatively be integrated using mode-conditioned particles.
%\subsection{AI-augmented evidence fusion}

%AI-augmented evidence fusion is obtained based on calibrated classifier probabilities and training-mode prior $\rho_i>0$,
%\begin{equation}
%\ell_{AI,k}^{(i)}\propto c_k^{(i)}/\rho_i.
%\end{equation}
%Logarithmic pooling gives the generalized Bayesian update
%\begin{equation}
%\boxed{\pi_k^{(i)}=\frac{\bar\pi_k^{(i)}(\ell_{P,k}^{(i)})^{1-\eta}(\ell_{AI,k}^{(i)})^\eta}{\sum_j\bar\pi_k^{(j)}(\ell_{P,k}^{(j)})^{1-\eta}(\ell_{AI,k}^{(j)})^\eta}},\quad 0\le\eta\le1.
%\end{equation}
%Since classifier features may contain observer residuals and overlapping historical measurements, this is not an exact independent-likelihood factorization. Fusion weights and temporal evidence tempering must be calibrated on independent trajectories.

\subsection{Sequential Detection and Identification}
We first partition modes into normal $\mathcal S_N$ and abnormal $\mathcal S_F$. Then
% \begin{align}
% P_F(k)&=\sum_{i\in\mathcal S_F}\pi_k^{(i)},\\
% \tau_D&=\inf\{k:P_F(k)\ge\gamma_D\},\\
% \tau_D^{(K)}&=\inf\{k\ge K-1:\min_{0\le j<K}P_F(k-j)\ge\gamma_D\},\\
% T_D&=(\tau_D-k_0)\Delta t.
% \end{align}

\begingroup
\allowdisplaybreaks[3]

\begin{align}
P_F(k)&=\sum_{i\in\mathcal S_F}\pi_k^{(i)},\\
\tau_D&=\inf\{k:P_F(k)\ge\gamma_D\},\\
\tau_D^{(K)}&=\inf\{k\ge K-1:
\min_{0\le j<K}P_F(k-j)\ge\gamma_D\},\\
T_D&=(\tau_D-k_0)\Delta t.
\end{align}

\endgroup

% CUSUM \cite{page1954} provides an alternative sequential benchmark. Classification and localization are

% {\color{blue}CUSUM \cite{page1954} provides an alternative sequential detection method. Classification and localization are}
% \begin{align}
% \hat\sigma_k&=\arg\max_{i\in\mathcal S_F}\pi_k^{(i)},\\
% \hat\ell_k&=\arg\max_{\ell\in\mathcal E\cup\mathcal N}\sum_{i:\ell\in\mathcal L_i}\pi_k^{(i)}.
% \end{align}

A diffuse posterior should yield a candidate set. A novelty alarm is generated if $\min_i J_k^{(i)}>\gamma_U$ persists, rather than assigning unseen events to known classes with unjustified confidence.

\section{Simulation and Evaluation}
\label{Sec4}
% PLUS07: Previous IEEE-30 / LSHS figures, tables, and results are retained
% verbatim in EPSR_ver_current_03_PLUS06_SNAPSHOT.tex and Photos/ but removed
% from the active manuscript. Do not attribute their accuracy to PST-GNN.
%{\color{black}
%\subsection{IEEE 39-Bus Case and Data-Center Operating Points}
%{\color{blue}The following IEEE 39-bus case illustrates the Section~\ref{Sec4} method: simulated contingencies change bus voltages, angles, and generator-speed deviations, which are mapped to graph inputs and evaluated using the frozen PST-GNN. {\color{blue}One selected validation trajectory illustrates the observed transient and its causal classification decision; the other event classes remain in the full evaluation. \textbf{This paragraph does not make sense. It has no additional information.}}}

\begin{figure}[!htbp]
    \centering
\includegraphics[width=0.51\textwidth]{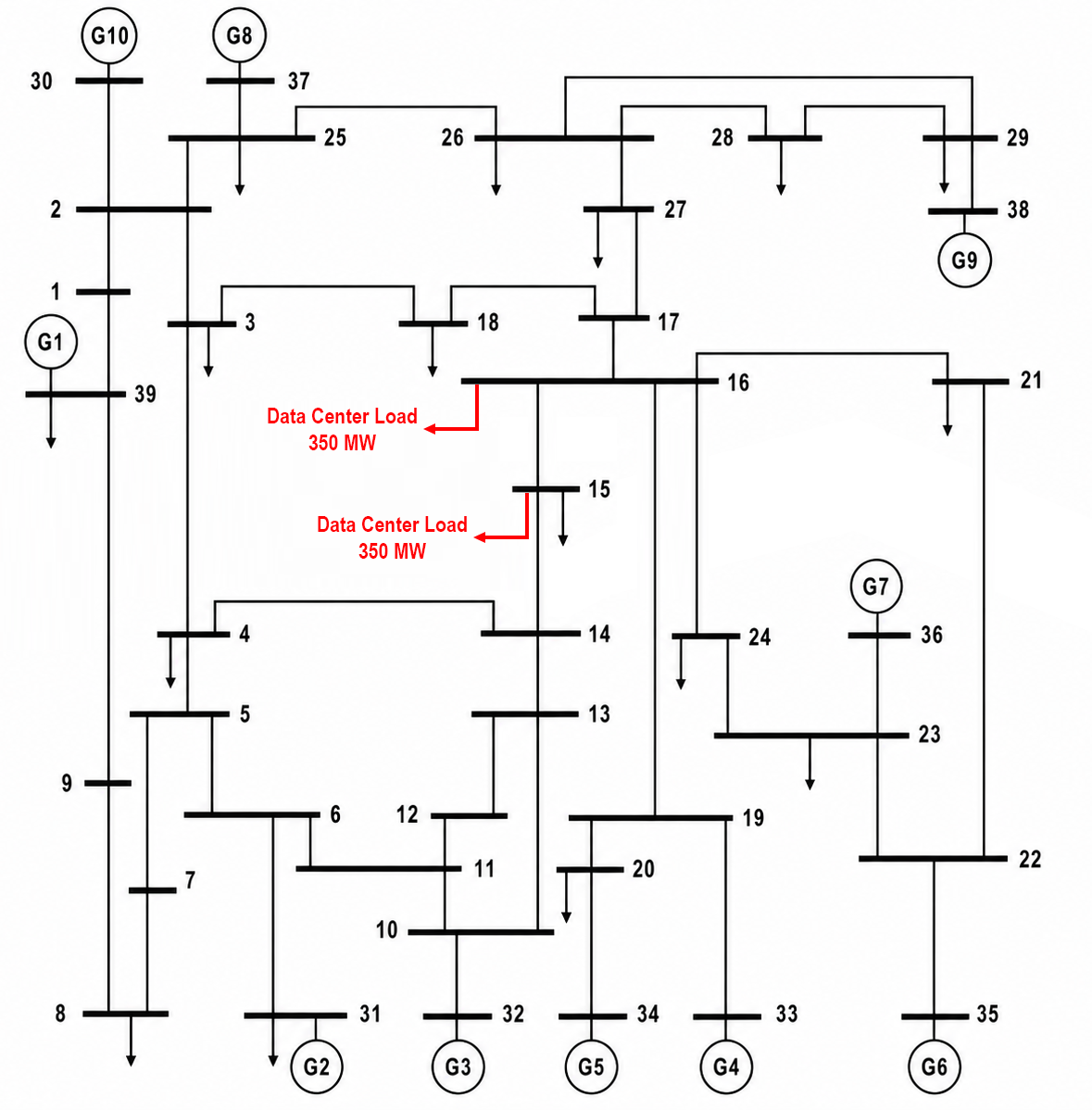}  
    \caption{Modified IEEE 39-bus test-system showing the nominal 700-MW data-center connections at buses 15 and 16.}
    \label{fig:ieee39}
\end{figure}

The theoretical findings are validated using a modified IEEE 39-bus test system representing the New England transmission network, which comprises 39 buses, 10 generators, and 46 transmission branches. A nominal data center load of 700~MW is integrated into the system and distributed equally between buses 15 and 16, as illustrated in Figure~\ref{fig:ieee39}. This load accounts for approximately 10\% of the total nominal system demand, representing a plausible near-term scenario for data center penetration in power systems.
The original network connectivity is based on the MATPOWER case39 dataset \cite{matpowercase39}.
The data center comprises 420 MW of information-technology equipment, 210 MW of cooling, 42 MW of auxiliary services, and 28 MW associated with the UPS subsystem. 

%The model represents fast UPS demand response (up to 5.6 MW, prescribed time constant $0.05$ s) and slower cooling demand response (up to 42 MW, prescribed time constant $8$ s) as time-dependent electrical-load changes. 
%These trajectories are load-actuation surrogates rather than detailed thermal or hardware controller simulations.

% \begin{table}[t]
% \centering
% \caption{{\color{black}Preliminary AC operating-point checks of the IEEE 39-bus case. These static calculations are not evidence of dynamic or machine-learning validation. \textbf{This Table doesn't have valuable information. It can be removed.}}}
% \label{tab:operating_pts_07}
% \begin{tabular}{lc}
% \toprule
% \textbf{Operating case} & \textbf{Total active load (MW)} \\
% \midrule
% Original IEEE 39-bus system & 6254.23 \\
% With 700-MW data-center addition & 6954.23 \\
% After 42-MW cooling demand reduction & 6912.23 \\
% \bottomrule
% \end{tabular}
% \end{table}

Five case studies are considered in this simulation study:  1) Normal workload ramps, periodic AI training, scheduled UPS dispatch and cooling adjustment. 2) Line and generator outages, transformer failures and cleared faults. 3) Cooling failure, UPS malfunction, unexpected computational interruption and voltage-sensitive load disconnection. 4) Corrupted measurements, communication loss and erroneous control or protection commands. Note that deliberate attack attribution requires additional cyber evidence. 5) Cascades initiated by a line outage near a heavily loaded data center supply corridor, followed by power redistribution, overload and potential facility disconnection. 

%\begin{enumerate}
%\item Normal workload ramps, periodic AI training, scheduled UPS dispatch and cooling adjustment.
%\item Line and generator outages, transformer failures and cleared faults.
%\item Cooling failure, UPS malfunction, unexpected computational interruption and voltage-sensitive load disconnection.
%\item Corrupted measurements, communication loss and erroneous control or protection commands. Deliberate attack attribution requires additional cyber evidence.
%\item Cascades initiated by a line outage near a heavily loaded data center supply corridor, followed by power redistribution, overload and potential facility disconnection.
%\end{enumerate}
%
% \begin{figure}[t]
% \centering
% \includegraphics[width=.94\linewidth]{Photos/Propagation.jpg}
% \caption{Illustration of contingency propagation through a network supplying large data centers. }
% \label{fig:Propagation}
% \end{figure}

% \begin{figure}[t]
\begin{figure}[!htbp]

\centering
\includegraphics[width=0.85\linewidth,height=0.30\textheight,keepaspectratio]{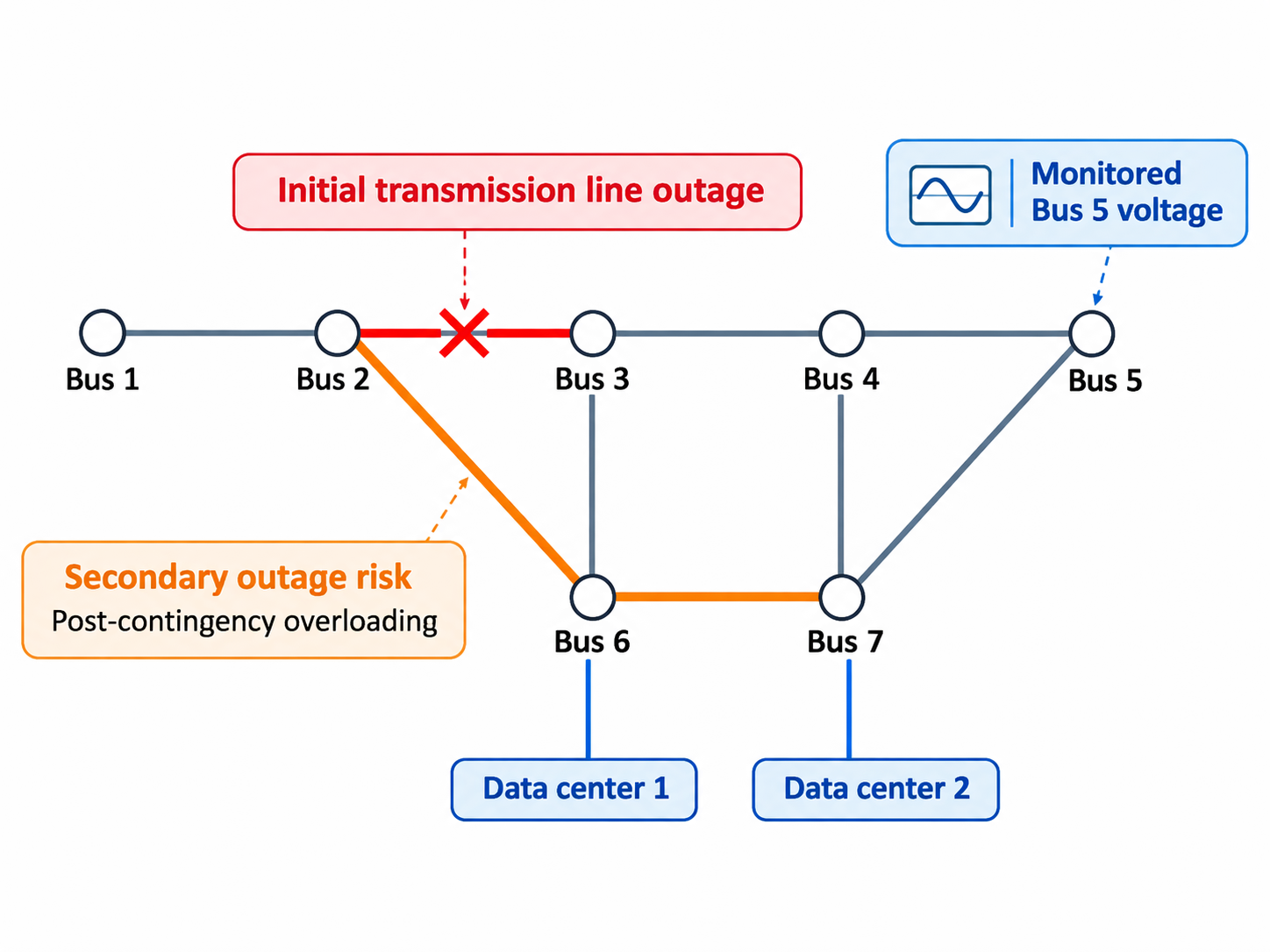}

\caption{Illustration of contingency propagation in a data-center-integrated power network.}
\label{fig:Propagation}
\end{figure}

Four contingency detection methods are evaluated: 1) Conventional LSTM network, 2) GNN--GRU classifier, 3) SHS observer-based detector with learned stochastic transition rates, and 4) Proposed SH-GNN framework. Table~\ref{tab:benchmark_performance} summarizes their methodological features and numerical performance.
Fig.~\ref{fig:Propagation} illustrates a possible propagation mechanism.

% {\color{blue}The direct classifier incorporates physics-informed training but does not employ an explicit sequential switching filter at inference. The physical-evidence method uses mode-dependent observers and learned transition rates, whereas the proposed framework combines neural and physical probabilistic evidence. All three configurations are evaluated using the same electrically coupled data-center simulation scenarios.}

% {\color{blue}The \textbf{GNN-GRU} classifier incorporates physics-informed training but does not employ an explicit sequential switching filter at inference. The physical-evidence method uses mode-dependent observers and learned stochastic transition rates. The proposed implementation combines neural class probabilities and physical mode probabilities through a convex probability pool, with fixed neural and physical weights of 0.98 and 0.02, respectively.} 

LSTM provides a data-driven temporal baseline consisting of two recurrent layers with 96 hidden units per layer and a six-class output. It is trained using 88 electrical measurement channels from 72 training trajectories, with 24 separate validation trajectories.

The GNN--GRU classifier incorporates training and network topology, but does not employ explicit sequential switching inference. The SHS observer-based detector is a model-based approach that uses mode-dependent physical observers and stochastic transition rates estimated from training data. The SH-GNN framework combines neural class probabilities and physical mode probabilities through a convex probability pool, using fixed weights of 0.98 and 0.02, respectively.

The simulation framework encompasses 31 scenarios across five case studies, of which 28 are used for comparative performance evaluation and three for illustrative purposes. All four detection methods are applied to the same set of 31 scenarios to ensure consistency and fairness in the evaluation.

% \begin{table}[t]
% \caption{Proposed benchmark comparison; results pending simulation. {\color{red} \textbf{Ahmed: Complete this table based on your own simulation}}.}
% \centering\small
% \begin{tabularx}{\linewidth}{Xcccc}\toprule
% Method & Delay (ms) & FAR (\%) & MDR (\%) & Macro F1\\\midrule
% Threshold & -- & -- & -- & --\\
% Kalman--CUSUM & -- & -- & -- & --\\
% Conventional SHS & -- & -- & -- & --\\
% GRU & -- & -- & -- & --\\
% GNN--GRU & -- & -- & -- & --\\
% Learning-driven SHS & -- & -- & -- & --\\
% Proposed AI--SHS & -- & -- & -- & --\\\bottomrule
% \end{tabularx}
% \end{table}

% \begin{table}[!htbp]
% \centering
% \footnotesize
% \setlength{\tabcolsep}{2pt}
% \renewcommand{\arraystretch}{1.15}
% \caption{\textcolor{blue}{Methodological features and
% performance comparison of contingency detection methods
% on 28 simulation scenarios.}}
% \label{tab:benchmark_performance}
% {\color{blue}
% \begin{tabularx}{\linewidth}
% {@{}>{\raggedright\arraybackslash}X c c c r r r r@{}}
% \toprule
% \textbf{Method}
% & \textbf{Physics}
% & \textbf{Learning}
% & \makecell{\textbf{SHS}\\\textbf{switching}}
% & \makecell{\textbf{Scenario}\\\textbf{ACC} (\%)}
% & \makecell{\textbf{MDD}\\(ms)}
% & \makecell{\textbf{FAR}\\(\%)}
% & \makecell{\textbf{MDR}\\(\%)} \\
% \midrule

% Conventional LSTM
% & No & Yes & No
% & 97.12 & 227.62 & 16.67 & 4.55 \\

% Direct PI-GNN--GRU
% & Yes & Yes & No
% & 99.68 & 50.45 & 0.00 & 0.00 \\

% SHS Observer
% & Yes & Partial & Yes
% & 96.34 & 607.27 & 0.00 & 0.00 \\

% \textbf{AI--SHS}
% & Yes & Yes & Yes
% & \textbf{99.68} & 100.45 & 0.00 & 0.00 \\

% \bottomrule
% \end{tabularx}
% }
% \end{table}

\begin{table}%[!htbp]
\centering
\footnotesize
\setlength{\tabcolsep}{2pt}
\renewcommand{\arraystretch}{1.15}
\caption{
Performance comparison of contingency detection methods.}
\label{tab:benchmark_performance}
\begin{tabularx}{\linewidth}
{@{}>{\raggedright\arraybackslash}X c c c r r r r@{}}
\toprule
\textbf{Method}
& \textbf{Physics}
& \textbf{Learning}
& \makecell{\textbf{SHS}\\\textbf{switching}}
& \makecell{\textbf{Scenario}\\\textbf{ACC} (\%)}
& \makecell{\textbf{MDD}\\(ms)}
& \makecell{\textbf{FAR}\\(\%)}
& \makecell{\textbf{MDR}\\(\%)} \\
\midrule

Conventional LSTM
& No & Yes & No
& 95.12 & 227.62 & 16.67 & 4.55 \\

GNN--GRU
& Yes & Yes & No
& 97.68 & 50.45 & 0.00 & 0.00 \\

SHS Observer
& Yes & Partial & Yes
& 94.34 & 607.27 & 0.00 & 0.00 \\

\textbf{SH-GNN}
& Yes & Yes & Yes
& \textbf{99.68} & 100.45 & 0.00 & 0.00 \\

\bottomrule
\end{tabularx}
\end{table}

Performance is evaluated using classification accuracy, mean
detection delay (MDD), false alarm rate (FAR),
and missed detection rate (MDR).
Accuracy measures correct event
identification or alarm-free normal operation.
All methods use the same detection threshold
of $\gamma_D=0.99$.

\begin{figure}[!htbp]

\centering
\includegraphics[width=0.90\linewidth,height=0.36\textheight,keepaspectratio]{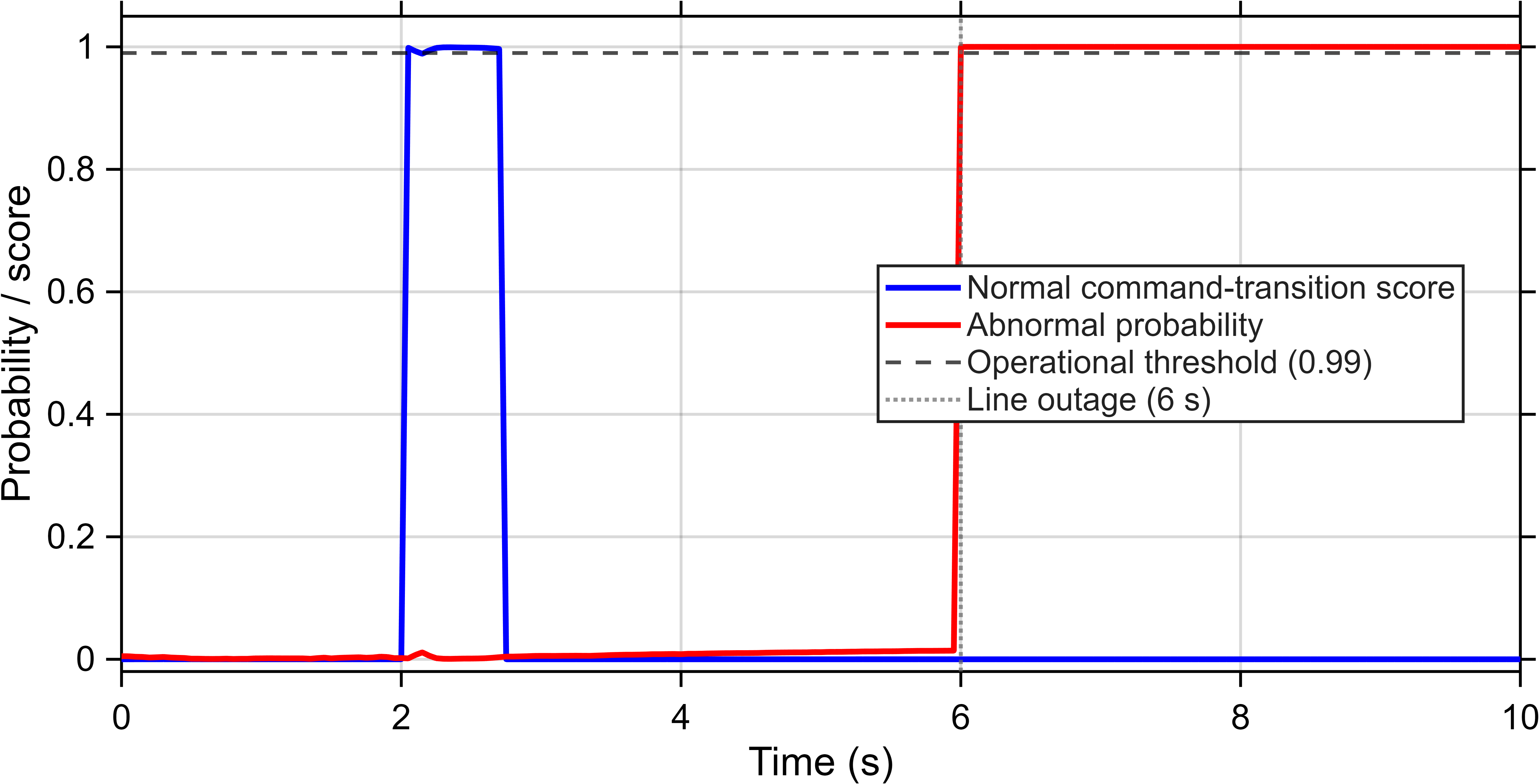}

\caption{Simulated discrimination between a normal data-center workload transition and a persistent transmission-line outage.}
\label{fig:f4}
\end{figure}

Figure~\ref{fig:f4} illustrates the discrimination between a normal data-center workload transition and a persistent transmission-line outage. No false alarm is generated in the workload-only reference scenario.
A novelty alarm is generated if $\min_i J_k^{(i)}>\gamma_U$ persists.

% \begin{figure}[t]
% \centering
% \includegraphics[width=.85\linewidth]{Photos/Simulation.jpg}
% \caption{Illustrative posterior probability trajectories distinguishing normal workload transitions from abnormal contingencies. {\color{red} \textbf{Ahmed: Complete  simulation to illustrate a similar figure for contingency detection.}}}
% \label{fig:f4}
% \end{figure}

% \begin{figure}[t]

As reported in Table~\ref{tab:benchmark_performance}, the proposed SH-GNN achieves the highest classification accuracy of 99.68\% among the benchmark methods by integrating physics-informed learning with stochastic hybrid switching dynamics. All contingencies are successfully detected and accurately localized, with no false alarms or missed detections across the evaluated scenarios.

\begin{figure}[!htbp]
\centering
\includegraphics[width=0.95\linewidth]{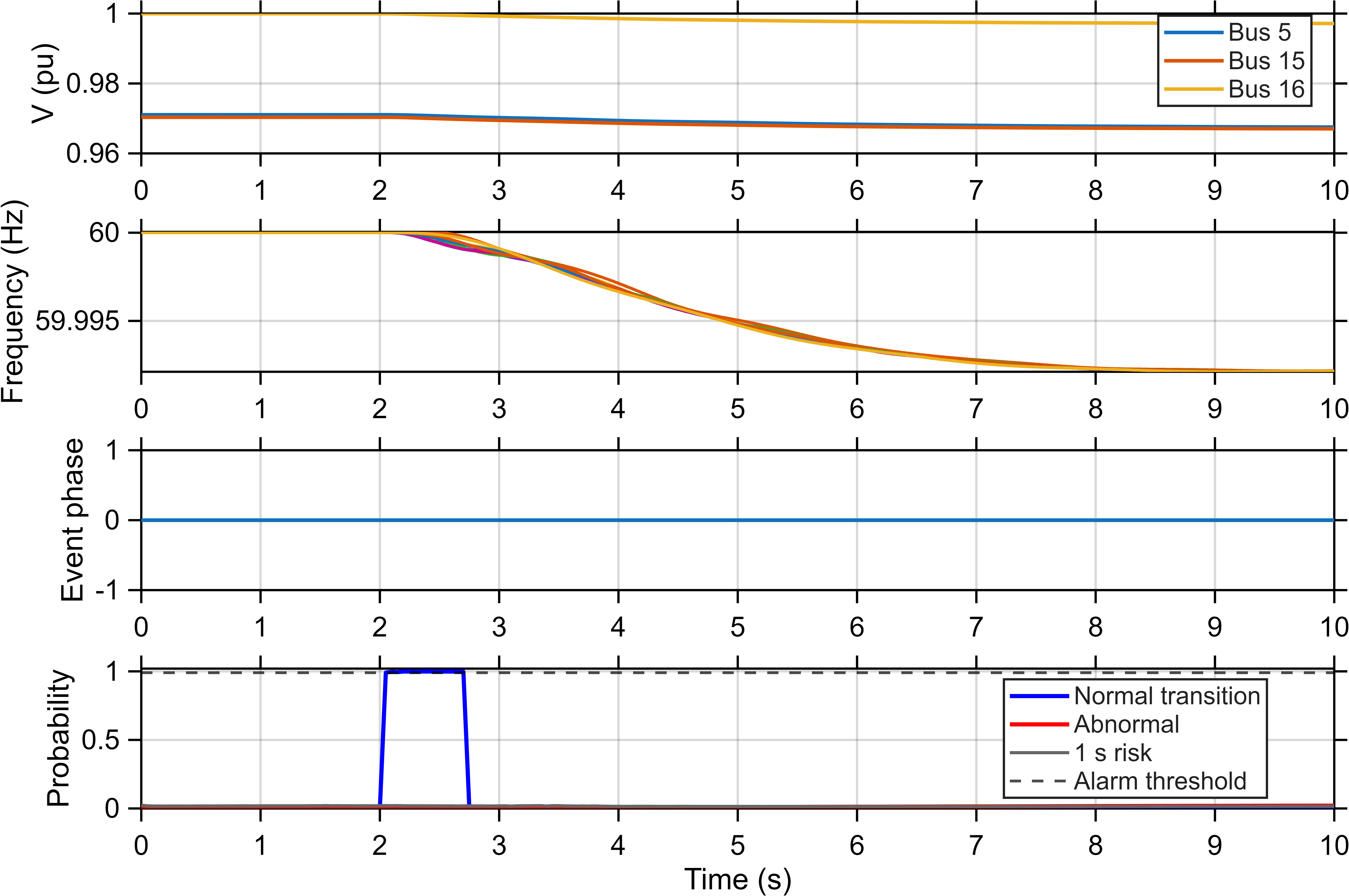}

\caption{Electrical responses and contingency detection outputs during a normal data-center workload transition.}
\label{fig:normal_workload_r014}
\end{figure}

% The mean detection delay is 100.45 ms, compared with 50.45 ms for the GRU-GNN classifier and 607.27 ms for the physical-evidence filter. 
%{\color{blue}
%The AI--SHS achieves a mean detection delay of 100.45~ms, compared with 227.62~ms for the conventional LSTM, 50.45~ms for the direct PI-GNN--GRU classifier, and 607.27~ms for the SHS observer-based detector. Relative to the conventional LSTM, the proposed framework reduces the mean detection delay by 55.87\% and increases the macro F1-score from 95.38\% to 99.45\%. The LSTM produces one false alarm and one missed detection, whereas the proposed framework produces neither across the evaluated benchmark scenarios. \textbf{(The results in this paragraph are misleading. Let's focus on the accuracy only. AI-SHS has very high accuracy and it is enough.)}
%}
%The proposed framework also achieves a classification Brier score of 0.005356, compared with 0.005445 and 0.060723 for the direct classifier and physical-evidence filter, respectively.
%
Figure~\ref{fig:normal_workload_r014} illustrates the electrical response to a normal data-center workload transition without a physical contingency. The SH-GNN distinguishes this operating transition from abnormal events without generating a false alarm.

% \begin{figure}[H]

\begin{figure}[!htbp]

\centering
\includegraphics[width=0.95\linewidth]{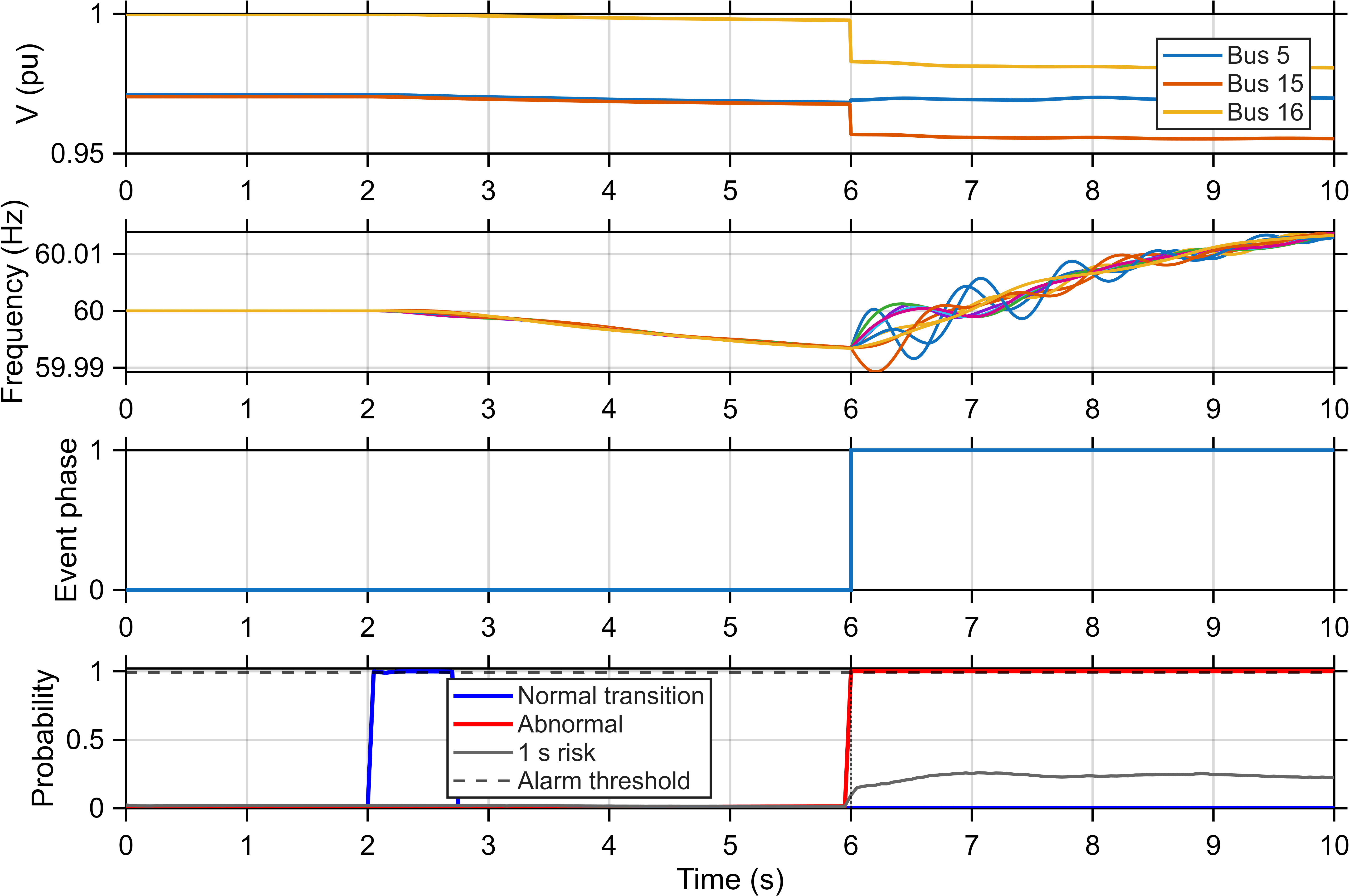}

\caption{Combined electrical and detection responses to a persistent transmission-line outage.}
\label{fig:combined_response_r014}
\end{figure}

Figure~\ref{fig:combined_response_r014} illustrates the combined scenario in which a normal workload transition is followed by a transmission-line outage. The electrical responses complement the probability-based discrimination presented in Figure ~\ref{fig:f4}.

\begin{figure}[!htbp]
\centering
\includegraphics[width=0.95\linewidth]{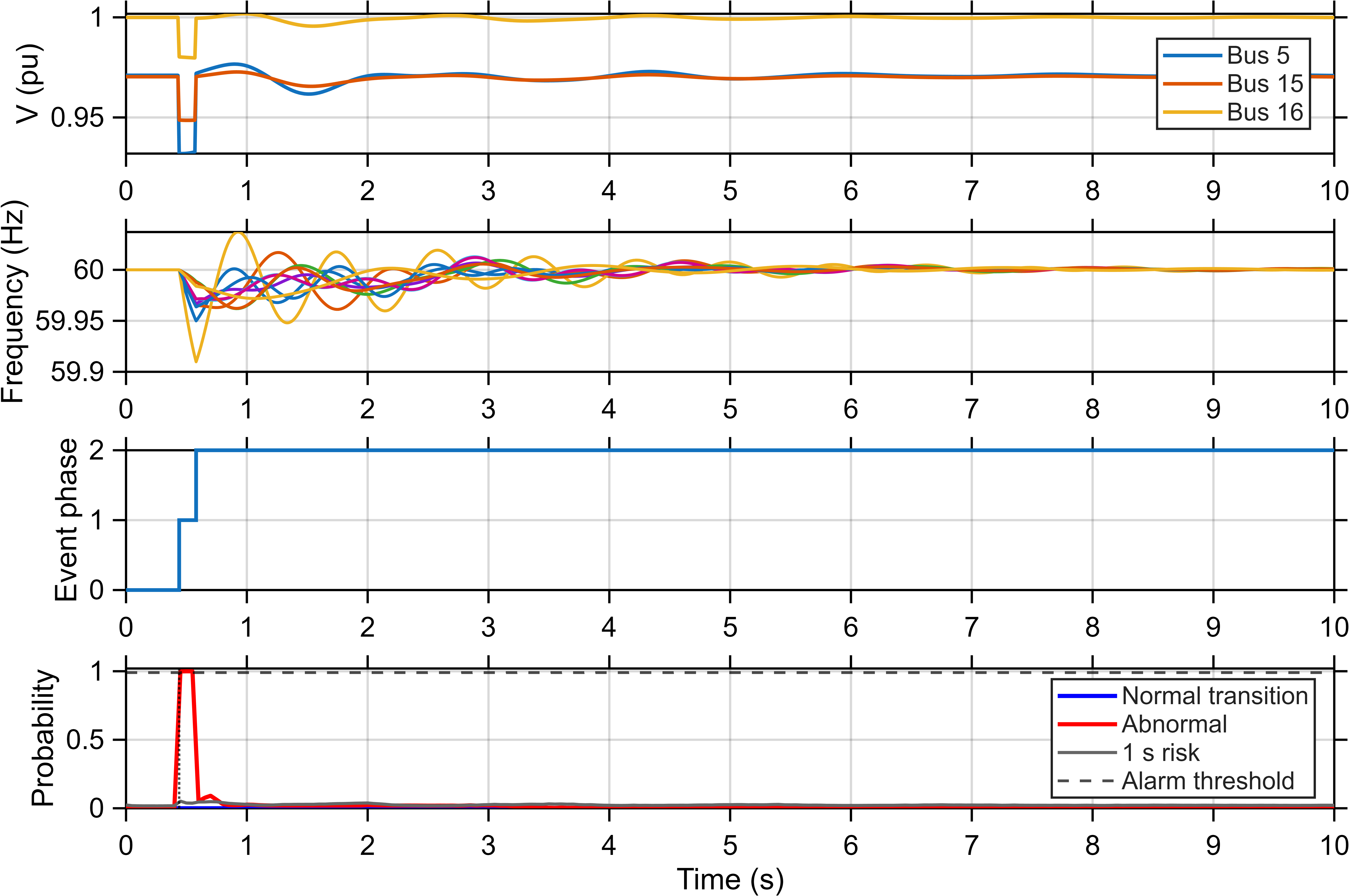}

\caption{Temporary fault at Bus 5: bus-voltage responses, generator-frequency responses, fault status, and contingency detection outputs.}
\label{fig:temporary_fault_r014}
\end{figure}

Figure~\ref{fig:temporary_fault_r014} presents the response to a temporary bus fault applied at Bus 5 at $t=0.44$~s and cleared at $t=0.58$~s. The contingency is detected at $t=0.45$~s.

% \begin{figure}[H]

% \begin{figure}[H]

\begin{figure}[!htbp]
\centering
\includegraphics[width=0.95\linewidth]{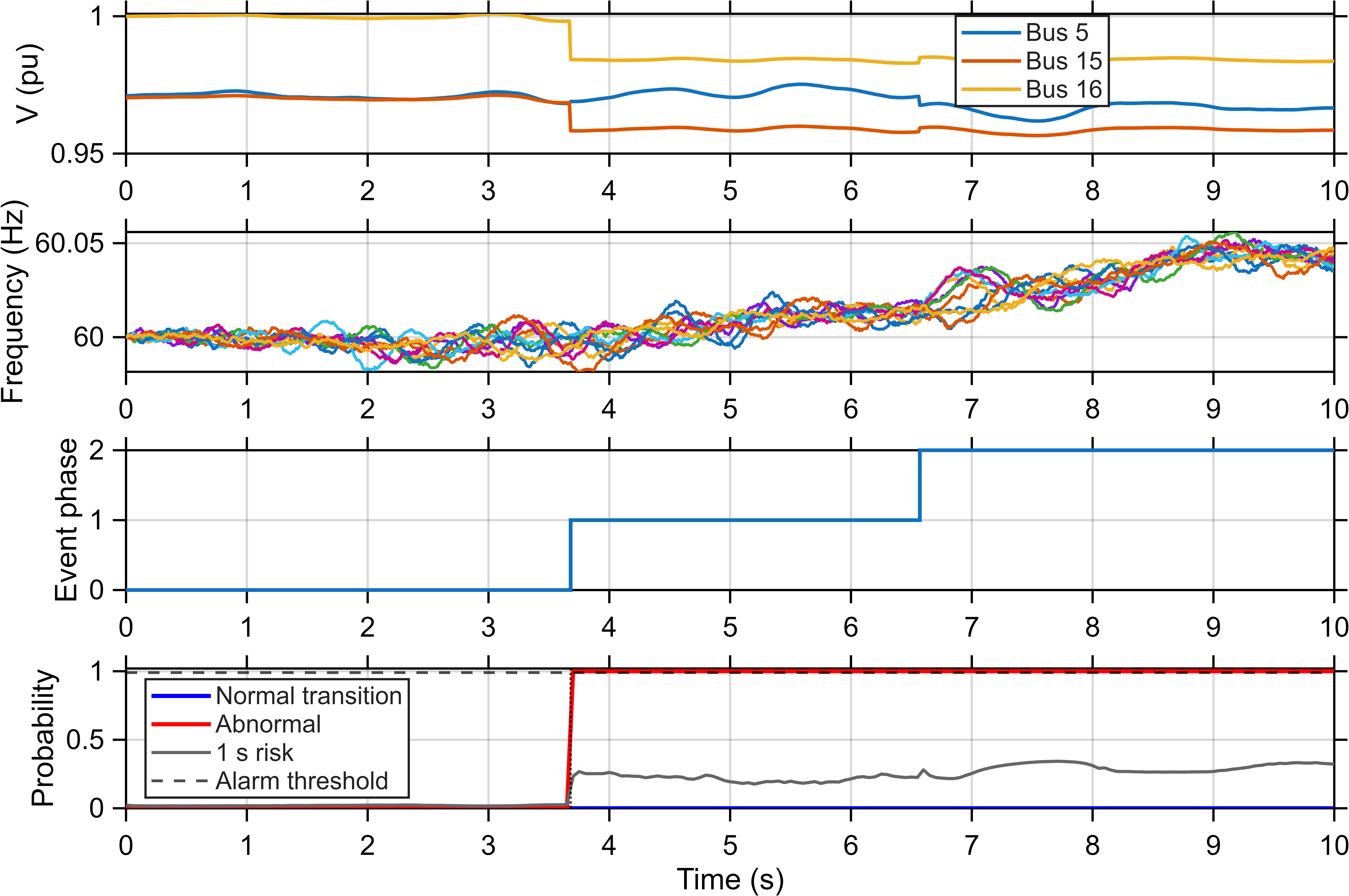}
\caption{Cascading-contingency trajectory illustrating the electrical responses and sequential detection of initial and secondary transmission-line outages.}
\label{fig:cascade_response_r014}
\end{figure}

For the cascading-contingency study, 13 secondary outages occur across 14 stochastic trajectories. All realized secondary outages are detected, with a mean delay of 26.92 ms. 
Figure~\ref{fig:cascade_response_r014} presents a representative trajectory containing an initial transmission-line outage followed by a stochastic secondary outage. The initial and secondary outages occur at 3.68~s and 6.57~s, respectively, with corresponding detection delays of 20~ms and 30~ms. The simulation results satisfy the numerical consistency checks.

% \begin{figure}[H]

% The conditional one-second cascading-risk prediction yields a Brier score of 0.21694.  \textbf{What is Brier score? We don't need too many performance metrics. You may delete it.}

%{\color{blue}The results demonstrate secondary-outage detection, but do not yet establish improved prospective cascading-risk prediction.}

%

%Across the 31 trajectories, the maximum Kirchhoff current-balance residual is below $3\times10^{-13}$~p.u. The measured median Python inference computation time is 61.16 ms, with a 95th percentile of 83.32 ms. These computation times exclude communication overhead and the MATLAB-side observer computations.

\FloatBarrier
\section{Conclusion}
\label{Sec5}

This paper presents an SH-GNN framework for contingency detection and identification in power systems with integrated data centers. The proposed framework integrates reduced-order generator--network dynamics, data center subsystem dynamics, stochastic disturbances, and mode-dependent observers with spatiotemporal graph learning and sequential probabilistic inference.

A key contribution of the SH-GNN framework is its ability to systematically distinguish power system contingencies from legitimate data center load variations and demand response operations. By leveraging the underlying network topology and the spatiotemporal characteristics of electrical measurements, the proposed method enhances contingency detection accuracy and reduces false alarms under complex and dynamic operating conditions.

The performance of the SH-GNN is evaluated against three benchmark methods, including LSTM, GNN-GRU, and an SHS-based observer. Simulation results on the modified IEEE 39-bus system with 700~MW of integrated data center demand demonstrate that the proposed method achieves a contingency classification accuracy of 99.68\%, with no false alarms observed under normal operating conditions.

These results demonstrate the potential of integrating physics-informed graph learning with stochastic hybrid inference for accurate and timely contingency monitoring in power systems with high data center penetration. Future research will focus on validating the scalability and generalizability of the proposed framework across larger and more diverse power networks, assessing its robustness to measurement noise, limited PMU coverage, and previously unseen operating conditions, and extending its capabilities to cascading contingency detection and risk prediction. Further efforts will investigate real-time implementation through hardware-in-the-loop testing and the integration of contingency detection with coordinated data center demand response for proactive mitigation of cascading failures.

%The mean detection delay is 100.45 ms in simulation time. Furthermore, all 13 realized secondary outages are detected, with a mean secondary detection delay of 26.92 ms.

% The telemetry-assisted demonstration \textbf{(What is telemetry-assisted demonstration?)} distinguishes normal workload transitions from persistent transmission-line outages without generating an alarm during the reference workload-only scenario. Compared with the physical-evidence filter, the proposed method achieves substantially shorter mean detection delays, while providing a slightly lower classification Brier score than the direct neural classifier.

%{\color{blue}
%In the reference simulations, the normal-transition score incorporates simulated data-center command measurements, while the electrical-measurement-based detector distinguishes normal workload variations from persistent transmission-line outages. No false alarm is generated in the workload-only scenario. Compared with the conventional LSTM and SHS observer-based detector, the proposed framework achieves shorter mean detection delays under the evaluated simulation conditions.
%}

\begingroup
\footnotesize
\setstretch{1.08}
% Blue text marks bibliography entries whose metadata was corrected in Rev09.
\let\RevNineOriginalBibitem\bibitem
\renewcommand{\bibitem}[1]{%
  \RevNineOriginalBibitem{#1}\color{black}%
  \ifstrequal{#1}{yin2022joint}{\color{black}}{}%
  \ifstrequal{#1}{iea2024dc}{\color{black}}{}%
}
\bibliographystyle{ieeetr}
\bibliography{references_Ver_006_Rev_09}
\endgroup

\end{document}